\documentclass[
    aps, 
    prx, 
    reprint, 
    superscriptaddress, 
    nofootinbib 
]{revtex4-2}

\usepackage{graphicx}
\usepackage{xcolor}
\usepackage{dcolumn}
\usepackage{bm}
\usepackage{hyperref}
\hypersetup{
    colorlinks=true,
    linkcolor=blue,
    citecolor=blue,   
    urlcolor=blue     
}
\usepackage{physics}
\usepackage{siunitx}
\usepackage{amsmath,amsfonts}

\begin{document}

\title{Kibble--Zurek-like defect scaling at a weak first-order transition on a Rydberg quantum simulator}

\author{Ammar Ali}
\email[]{aali33@ncsu.edu}
\altaffiliation[Current address: ]{North Carolina State University.}
\affiliation{Department of Physics and Astronomy, Purdue University, West Lafayette, IN, 47906, USA}

\author{C.-C. Joseph Wang}%
\affiliation{Quantum Information Science Section, Oak Ridge National Laboratory, Oak Ridge, TN 37831, USA}

\author{Mao Lin}
\affiliation{Amazon Braket, Seattle, WA, 98170, USA}

\author{Amit Jamadagni}%
\affiliation{Quantum Information Science Section, Oak Ridge National Laboratory, Oak Ridge, TN 37831, USA}

\author{Arnab Banerjee}
\email[]{arnabb@purdue.edu}
\affiliation{Department of Physics and Astronomy, Purdue University, West Lafayette, IN, 47906, USA}

\author{Phillip C. Lotshaw}
\email[]{lotshawpc@ornl.gov}\thanks{This manuscript has been authored by UT-Battelle, LLC, under contract DE-AC05-00OR22725 with the US Department of Energy (DOE). The US government retains and the publisher, by accepting the article for publication, acknowledges that the US government retains a nonexclusive, paid-up, irrevocable, worldwide license to publish or reproduce the published form of this manuscript, or allow others to do so, for US government purposes. DOE will provide public access to these results of federally sponsored research in accordance with the DOE Public Access Plan ( https://www.energy.gov/doe-public-access-plan ).}
\affiliation{Quantum Information Science Section, Oak Ridge National Laboratory, Oak Ridge, TN 37831, USA}

\date{\today}

\begin{abstract}
The Kibble--Zurek mechanism (KZM) provides a universal framework for understanding non-equilibrium defect formation across continuous phase transitions, but the extent to which similar physics is present in weak first-order transitions remains theoretically unsettled and experimentally elusive. Here, we investigate the quench dynamics of a 180-atom geometrically frustrated triangular lattice using a programmable Rydberg atom quantum processor. Linearly driving the system from a disordered state into the $1/3$-filling ordered phase across a weak first-order transition, we track zero-dimensional vortices, one-dimensional domain walls, and the correlations for various sweep rates and final detunings. Within a time window comparable to the coherence time, both defect densities follow power laws in the quench time that collapse independently of the final quench depth, as expected from freeze-out. The two defect densities yield mutually consistent effective exponents. An independent correlation length, extracted from the order-parameter correlations on the dual lattice, also collapses but grows with a markedly larger exponent, while the conventional estimate from the structure factor is strongly affected by the finite size of the array. This suggests that the physics of this transition goes beyond the standard KZM picture, in which all observables share the same length scale. Our results demonstrate how programmable quantum simulators can test non-equilibrium scaling theories in regimes that are challenging for classical simulation.
\end{abstract}

\maketitle

\section{Introduction}
Programmable Rydberg atom devices are emerging as a versatile platform for probing many-body physics in regimes that are challenging for classical simulation. For example, Rydberg devices have been used to explore quantum phases of matter~\cite{ebadi2021, scholl2021, semeghini2021, vahagn2026}, and to study the evolution dynamics of many-body systems~\cite{bernien2017, bluvstein2021}. Furthermore, frustrated quantum systems are notoriously difficult to study classically in more than one dimension, due to the sign problem in quantum Monte Carlo simulations~\cite{troyer2005, henelius2000} and the prohibitive growth of entanglement in tensor-network methods~\cite{schollwock2011}, severely limiting the tractable system sizes. Leveraging the inherent long-range repulsive interactions of Rydberg atoms, we realize one such frustrated system, the triangular lattice, and study its non-equilibrium dynamics in a 180-atom system.

The triangular Rydberg lattice was first realized experimentally in Ref.~\cite{scholl2021}, where the $1/3$ and $2/3$ phases were prepared starting from the disordered phase. Its phase diagram was explored numerically in Ref.~\cite{li2022}, which identified additional $1/4$, $1/7$, and stripe phases. Reference~\cite{guo2023} studied numerically the ``order-by-disorder'' phase at $1/2$ filling and its thermal phase transitions, and the quantum phase transition between the $1/3$ and $2/3$ phases was recently studied analytically in Ref.~\cite{bombieri2025}. Here, we focus on the transition between the disordered phase and the $1/3$ phase. This transition is reported to be weakly first order in the (2+1)D three-state Potts model universality class~\cite{domany1978, janke1997, li2022}, thus providing a natural playground for studying its quench dynamics. The same transition occurs in the frustrated magnet TmMgGaO$_4$, whose magnetic measurements were recently reproduced one-to-one with a Rydberg quantum simulator~\cite{leclerc2026}.

Non-equilibrium dynamics have been widely studied recently through the lens of the Kibble--Zurek mechanism (KZM)~\cite{delcampo2014}. The KZM predicts that a system driven across a continuous phase transition forms topological defects whose density decreases as a power law of the quench time, with an exponent set by the universality class.
Experimentally, the KZM has been shown to hold in 1D transverse-field Ising systems~\cite{keesling2019, king2022}, the 2D transverse-field Ising model on the square lattice~\cite{ebadi2021}, and higher-dimensional spin glasses~\cite{king2025}. More recent studies, however, have found deviations from the KZM when systems are driven deep into the ordered phase or held after the ramp~\cite{ali2024, andersen2024, manovitz2024}. These deviations were explained by competing coarsening dynamics, which modify the expected scaling laws~\cite{samajdar2024}. For sufficiently fast quenches, the defect density has been predicted~\cite{zeng2023} and observed~\cite{rao2025} to saturate and become independent of the quench rate. Deviations have also been found in the defect statistics, by comparing the scaling of the mean number of defects with that of its variance~\cite{balewski2025}.

A natural extension considers transitions that are first order rather than continuous~\cite{qiu2020}. At a weak first-order transition, the order parameter jumps by only a small amount, and the correlation length becomes large without diverging~\cite{demidio2023, gangat2024}. It is therefore conceivable that the KZM could apply under fast driving, when the system freezes out before the details of the transition come into play, as for a continuous transition. This was recently shown numerically for a classical transition~\cite{suzuki2024a} and in a semi-classical analysis of a quantum transition~\cite{suzuki2024b}, where the defect density $\rho$ is the sum of a KZM part $\rho_{\text{KZM}}$ and a first-order (nucleation) contribution $\rho_{\text{1st order}}$. Experimentally, Kibble--Zurek-type scaling across first-order quantum phase transitions has so far been explored through the onset of spin excitations and the generated heat in spinor condensates~\cite{qiu2020, liang2021}, and through bubble nucleation in a trapped-ion chain~\cite{luo2025}.

In this work, we study the non-equilibrium dynamics across the weak first-order transition in the frustrated triangular Rydberg lattice. A 180-atom two-dimensional lattice gives direct access to the spatial structure left behind by the quench. From the same snapshots, we resolve point and line defects on the dual lattice and measure the correlations of the $\mathbb{Z}_3$ order parameter. This enables a stringent consistency test of the KZM, which ties all of these observables to a single freeze-out length and hence to a single exponent. To isolate the intrinsic bulk dynamics, we combine a systematic peeling of boundary layers with readout error mitigation, which we benchmark against matrix-product-state (MPS) simulations. We find similar scaling exponents for the two defect types, while the correlation length exponent is larger, inconsistent with expectations from the standard KZM.

\begin{figure*}[!t]
    \centering
    \includegraphics[width=1\linewidth]{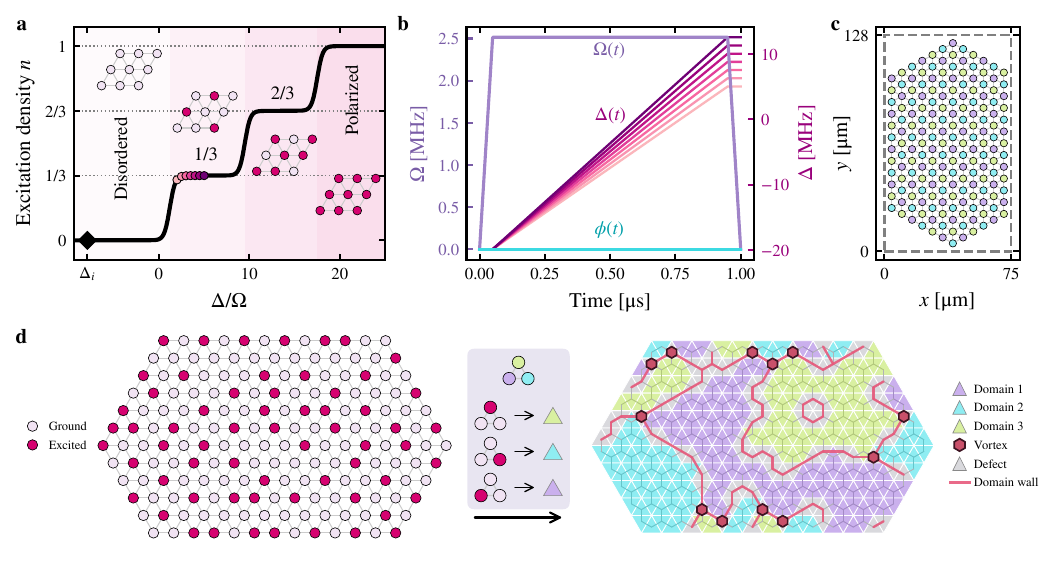}
    \caption{\textbf{Triangular lattice phase diagram, waveforms, lattice, and defects.} \textbf{a} Schematic phase diagram for the triangular Rydberg lattice at $R_b/a=1.2$~\cite{li2022, guo2023}. The round markers denote the final values $\Delta_f/\Omega$ of the quenches, which start deep in the disordered phase (black diamond). 
    \textbf{b} Quench waveforms. The Rabi frequency $\Omega(t)$ is ramped to its maximum value within $t_\text{ramp}$, after which the detuning $\Delta(t)$ is swept linearly from $\Delta_i$ to $\Delta_f$, shown for all seven final detunings $\Delta_f/\Omega = 2$--$5$ (colored as the markers in \textbf{a}). The phase $\phi(t)$ is kept at zero.
    \textbf{c} The 180-site lattice within the field of view of the device (dashed gray box). The three colors mark the three sublattices. 
    \textbf{d} (left) A sample shot at $\Delta_f/\Omega = 5$ and $t \approx \SI{0.55}{\us}$, rotated by $90^\circ$ clockwise relative to panel \textbf{c}. (middle) Dual mapping rules, with the sublattice colors (from panel \textbf{c}) of an example plaquette shown on top: a plaquette with exactly one excitation maps to a dual site colored by the sublattice of the excited atom, while plaquettes with fewer or greater numbers of excitations map to generic defects (gray). (right) The dual honeycomb lattice, with each dual site drawn as its plaquette, reveals the structure of the domains as well as the vortex and domain wall defects. Vortices are point defects where the three domains meet, and domain walls are the edges separating the domains.
    }
    \label{fig:intro}
\end{figure*}

\section{Model and quench protocol}
We study the triangular Rydberg lattice with the time-dependent Hamiltonian
\begin{align}
    \mathcal{H}(t) &= \frac{\Omega(t)}{2}\sum_i (e^{i\phi(t)}\ket{g_i}\bra{r_i} + \text{H.c.}) - \Delta(t) \sum_i \hat{n}_i \nonumber \\
    &+ \sum_{i<j} \frac{C_6}{|\vec{x}_i-\vec{x}_j|^6}\hat{n}_i\hat{n}_j.
\end{align}
Here, $\Omega$ is the Rabi frequency, $\phi$ is the phase of the drive, $\Delta$ is the detuning, $\ket{g_i}$ and $\ket{r_i}$ are the ground and Rydberg states of atom $i$ at position $\vec{x}_i$, $\hat{n}_i = \ket{r_i}\bra{r_i}$ is the Rydberg number operator, and $C_6$ is the interaction constant. We use QuEra's Aquila device~\cite{aquila}, accessed through Amazon Braket~\cite{braket}, which uses $^{87}$Rb atoms with $C_6 \approx \SI{862700}{\MHz \cdot \micro \meter^6}$. We set $\hbar = 1$ and quote $\Omega$, $\Delta$, and $C_6$ divided by $2\pi$ throughout.

We fix the ratio of the blockade radius $R_b = (C_6/\Omega)^{1/6}$ to the lattice spacing $a$ at $R_b/a = 1.2$, resulting in a lattice spacing $a \approx \SI{6.97}{\micro \meter}$. A sketch of the phase diagram at this ratio is shown in Fig.~\ref{fig:intro}\textbf{a}, as numerically computed in Refs.~\cite{li2022, guo2023}. With increasing $\Delta/\Omega$, the system passes from the disordered phase to the $1/3$ phase, where one of the three sublattices (Fig.~\ref{fig:intro}\textbf{c}) is excited, then to a $2/3$ phase, where two are excited, and finally to a fully polarized state. All our quenches begin in the disordered phase and end inside the $1/3$ phase.

We appeal to three guiding principles to derive our finite-cluster shape: (i) maximize the number of atoms in the tall geometry configuration ($\SI{75}{\micro \meter} \cross \SI{128}{\micro \meter}$, dashed box in Fig.~\ref{fig:intro}\textbf{c}), (ii) ensure commensurability with $\mathbb{Z}_3$ order by assigning equal numbers of atoms (60 each) to the three sublattices, and (iii) minimize boundary-induced bias toward any one sublattice by requiring that all three sublattices have equal numbers of boundary sites and equal numbers of missing nearest-neighbor bonds. As a result, we obtain the cluster shown in Fig.~\ref{fig:intro}\textbf{c} with 180 atoms.

To implement our quench protocol (Fig.~\ref{fig:intro}\textbf{b}), we start by ramping up $\Omega$ from zero to its maximum value $\Omega_\text{max} \approx \SI{2.5}{\MHz}$ in time $t_\text{ramp} = \SI{50}{\nano \second}$, which is the hardware time step limit. Then, the detuning $\Delta$ is swept linearly from its most negative value $\Delta_i = -\abs{\Delta_\text{max}} \approx \SI{-20}{\MHz}$ to a final value set by the ratio $\Delta_f/\Omega$ over a time $t$. We choose final values for $\Delta_f/\Omega$ ranging from 2 to 5 in steps of 0.5 (round markers in Fig.~\ref{fig:intro}\textbf{a}). Finally, $\Omega$ is ramped down to zero over the same time $t_\text{ramp}$, so that the full pulse lasts $t + 2t_\text{ramp}$. Throughout, we refer to the duration $t$ of the detuning sweep as the evolution time. By having $\abs{\Delta_i} \gg \abs{\Omega_\text{max}}$, we ensure that the initial product ground state $\bigotimes_i \ket{g_i}$ is a good approximation for the many-body ground state after turning on $\Omega$, providing a suitable start for KZM analysis with minimal initial defects.

\section{Kibble--Zurek mechanism}
The KZM is based on the adiabatic-impulse-adiabatic approximation, where a state that is quenched across a continuous quantum phase transition is taken to evolve adiabatically until its equilibrium relaxation time exceeds the quench timescale, causing the state to freeze near the critical region~\cite{delcampo2014}. Upon leaving the critical region, the state is no longer the ground state, since the Hamiltonian has changed. Instead, it consists of symmetry-broken ground-state domains, whose characteristic size is set by the correlation length $\xi$ at freeze-out and does not depend on the endpoint in the ordered phase:
\begin{equation}
    \xi \propto \tau_Q^{\frac{\nu}{1 + z \nu}}.
\end{equation}
Here, $\tau_Q$ is the quench time (the inverse quench rate scaled by $\Omega$), which in our setup is $\tau_Q = \Omega t / (\Delta_f - \Delta_i)$, $\nu$ is the correlation-length critical exponent, and $z$ is the dynamical critical exponent. We assume $z = 1$, as for Lorentz-invariant theories~\cite{sachdev2011}. The density of the defects that separate the domains then scales as
\begin{equation}
     \rho_d \propto \tau_Q^{\frac{-(D-d)\nu}{1 + z \nu}},
\end{equation}
where $D$ is the spatial dimension and $d$ is the dimension of the defects.

The critical exponent $\nu$ characterizes the divergence of the correlation length at a continuous phase transition, a behavior strictly absent in standard first-order transitions. However, in the subclass of weak first-order transitions, the correlation length becomes large but stays finite at the transition~\cite{demidio2023, gangat2024, binder1987}. Near such a transition, the system exhibits pseudo-critical scaling, allowing for the definition of effective critical exponents that govern the transient power-law behavior of observables as the transition is approached~\cite{binder1987, demidio2023}. Motivated by previous studies~\cite{suzuki2024a, suzuki2024b}, we investigate whether the KZM can approximately describe the quench dynamics across the weak first-order transition in our system.

The transition between the disordered and $1/3$ phases of the triangular Rydberg lattice is believed to be weakly first order. The reasoning proceeds in three steps. (i) The spatial symmetry breaking of the $1/3$ ordered phase exhibits $\mathbb{Z}_3$ symmetry, which for the 2D triangular lattice classical phase transition is known to belong to the 2D three-state Potts universality class~\cite{domany1978}. (ii) For the triangular Rydberg system, the quantum phase transition belongs to the (2+1)D three-state Potts universality class via the quantum-to-classical mapping~\cite{sachdev2011}. (iii) In 3D, the three-state Potts transition is weakly first order~\cite{herrmann1979, janke1997}. Taken together, these indicate that the Rydberg transition is weakly first order. Consistent with this, quantum Monte Carlo simulations at $R_b/a = 1.2$ find a first-order transition~\cite{guo2023}; we do not determine its order independently.

Because the 3D three-state Potts transition is first order, $\nu$ is not a universal critical exponent but an effective one that depends on the system sizes probed. For the classical model, Herrmann~\cite{herrmann1979} estimated $\nu = 0.40 \pm 0.13$ from the finite-size shift of the specific-heat maximum on cubic lattices of up to $20^3$ sites. Later work based on the leading partition-function zero~\cite{alves1991} found that the effective exponent drifts with the linear size $L$, from $\nu \approx 0.43$ for $L = 10$--$14$ to $\nu = 0.338(3)$ for $L = 30$--$36$. This drift is consistent with a crossover toward asymptotic first-order finite-size scaling, for which $\nu_{\mathrm{FSS}}=1/3$, the inverse of the dimension of the classical model~\cite{fisher1982}. Although this limiting value does not characterize a diverging correlation length, the range of effective exponents $\nu\approx 0.33$--$0.43$ provides context for our experimental results.

\section{Observables}
In our experiments, we monitor several observables:
\begin{itemize}
    \item Excitation density
    \begin{equation}
        n = \frac{1}{N}\sum_i \hat{n}_i
    \end{equation}
    targeting the $n=1/3$ phase.
    \item $\mathbb{Z}_3$ order parameter
    \begin{align}
        m &= \bar{n}_1 + \bar{n}_2 e^{\frac{2\pi i}{3}} + \bar{n}_3 e^{\frac{4 \pi i}{3}},\\ \bar{n}_s &= \frac{1}{N_s}\sum_{j \in \text{sublattice } s} \hat{n}_j,
    \end{align}
    where the sublattices are defined by three-coloring the lattice (Fig.~\ref{fig:intro}\textbf{c}).
    \item Correlation length $\xi_S$ extracted from the inverse half-width at half-maximum of the static structure factor
    \begin{equation}\label{eq:sf}
        S(\mathbf{k}) = \frac{1}{N} \sum_{i,j} \left( \langle \hat{n}_i \hat{n}_j \rangle - \langle \hat{n}_i \rangle \langle \hat{n}_j \rangle \right) e^{i \pi \mathbf{k} \cdot \frac{(\mathbf{r}_i - \mathbf{r}_j)}{a}}
    \end{equation}
    following standard protocols~\cite{manovitz2024} (see Appendix~\ref{app:sf} for more details).
    \item Dual-lattice correlation length $\langle\xi_c\rangle$ extracted from a generalized exponential fit to the connected correlator $G_c(r)$ of the local plaquette order parameter on the dual honeycomb lattice (Fig.~\ref{fig:intro}\textbf{d}), see Eq.~(\ref{eq:gc}) and text below (see Appendix~\ref{sec:gc} for more details).
\end{itemize}
We also characterize two types of defects: zero-dimensional vortices (density $\rho_{0d}$) and one-dimensional domain walls (density $\rho_{1d}$). To identify them, we map the triangular array to the dual honeycomb lattice, where each dual site corresponds to a triangular plaquette (Fig.~\ref{fig:intro}\textbf{d}). A plaquette with exactly one Rydberg excitation is assigned the domain of the excited sublattice, and a plaquette with more or fewer excitations is labeled a generic defect. Vortices are identified as topological point defects where all three distinct ground-state domains meet (hexagons in Fig.~\ref{fig:intro}\textbf{d}). The vortex density is defined as $\rho_{0d} = N_v / N_d$, where $N_v$ is the total number of vortices and $N_d$ is the number of dual sites.

Domain walls form the physical boundaries between distinct ordered regions, represented by strings connecting adjacent defect sites (pink lines in Fig.~\ref{fig:intro}\textbf{d}). The total domain wall length, $N_\text{DW}$, is primarily determined by the number of nearest-neighbor defect pairs on the dual lattice (strong edges), corresponding to edge-sharing plaquettes in the original lattice. However, we also account for edges connecting plaquette-neighbor defects (weak edges), which correspond to vertex-sharing plaquettes in the original lattice. These weak edges are added to $N_\text{DW}$ only if they bridge otherwise disconnected segments of the domain wall network. The domain wall density is normalized as $\rho_{1d} = N_\text{DW} / N_\text{strong}$, where $N_\text{strong}$ is the total number of strong edges in the dual lattice, proportional to the area of the original lattice.

The KZM~\cite{delcampo2014} then predicts the following scaling of $\rho_{0d}$, $\rho_{1d}$, and $\xi$ with the quench time $\tau_Q$:
\begin{equation}\label{eq:kzm}
    \rho_{0d} \propto \tau_Q^{\frac{-2\nu}{1 + z \nu}}, \qquad \rho_{1d} \propto \tau_Q^{\frac{-\nu}{1 + z \nu}}, \qquad \xi \propto \tau_Q^{\frac{\nu}{1 + z \nu}}.
\end{equation}
Since all three relations involve the same $\nu$, comparing the observables provides a consistency check. We test these relations on the Rydberg quantum processor, after describing how we account for hardware noise and boundary effects.

\section{Finite-size effects and noise}
\begin{figure*}[!tb]
    \centering
    \includegraphics[width=1\linewidth]{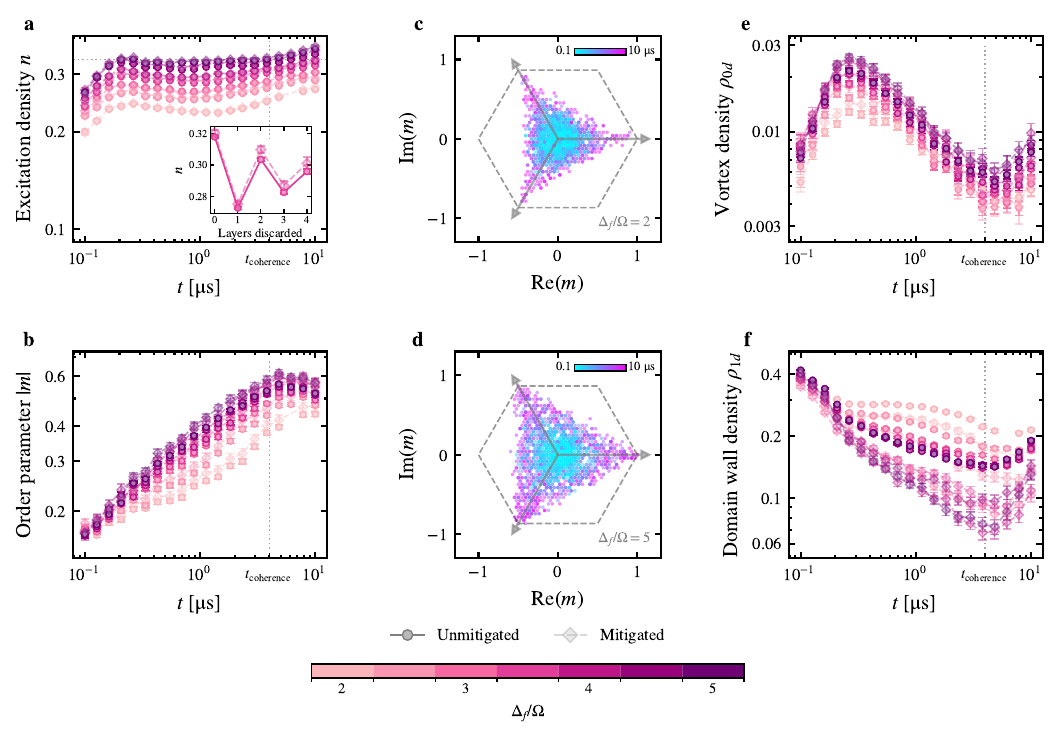}
    \caption{\textbf{Non-equilibrium behaviors in quantum quenches.} \textbf{a} The excitation density $n$ shows a rapid initial increase before plateauing at values increasing with $\Delta_f/\Omega$, consistent with expected $\mathbb{Z}_3$ order in the phase. Another increase is observed toward longer time points $> \SI{4}{\us}$, due to atom loss, likely stemming from thermal noise beyond the coherence time. (inset) Excitation density versus number of discarded boundary layers exhibits a decaying oscillation, shown for $\Delta_f/\Omega=3.5$ and $t \approx \SI{1.13}{\us}$. This is due to the less restrictive interactions on the outermost layer, making it more excited and, in turn, suppressing the excitations in the next layer, and so forth. \textbf{b} The magnitude of the order parameter $\abs{m}$ is steadily increasing with the evolution time $t$, as expected when approaching the adiabatic limit in the presence of KZM defects, until we exceed the coherence time. \textbf{c, d} Single-shot distribution of the complex order parameter $m$ for $\Delta_f/\Omega=2$ (\textbf{c}) and $\Delta_f/\Omega=5$ (\textbf{d}), colored by the evolution time. As the evolution time increases, $m$ grows outward toward the $1/3$ $\mathbb{Z}_3$ order values (vertices at angles $(0, 2\pi/3, 4\pi/3)$), reaching them at $\Delta_f/\Omega=5$ while remaining closer to the origin at $\Delta_f/\Omega=2$. Shown are the unmitigated results, symmetrized over all six permutations of the sublattice labels. \textbf{e} The vortex density $\rho_{0d}$ shows three regimes: a rise for the fastest quenches, a power-law decay at intermediate times, and a second rise due to decoherence and atom loss at long times. \textbf{f} The domain wall density $\rho_{1d}$ shows the same regimes but is much more sensitive to readout errors than the other observables. All results are shown for three discarded boundary layers, with similar behavior for other numbers of discarded layers. In \textbf{a} (including the inset), \textbf{b}, \textbf{e}, and \textbf{f}, error bars show standard errors of the mean over shots for unmitigated data and ZNE uncertainties for mitigated data (Appendix~\ref{sec:zne}).}
    \label{fig:time_evolution}
\end{figure*}

Rydberg atoms at the boundaries experience different local environments, and as such are more susceptible to excitations (inset of Fig.~\ref{fig:time_evolution}\textbf{a}). To isolate the intrinsic bulk behavior from boundary-induced effects, we employ a systematic layer-peeling analysis by discarding outer layers one by one. Starting from the full system of $N=180$ atoms, we evaluate the observables for reduced system sizes of $180 \to 135 \to 96 \to 63 \to 36$ atoms as we peel layers 1 through 4. Although this procedure progressively suppresses boundary-driven excitations and helps reveal intrinsic bulk ordering, it also reduces the effective system size, leaving us with a smaller bulk. In the following discussion, we focus on results where three layers have been discarded to retain a substantial bulk while mitigating the boundary effects. The qualitative trends remain consistent across all peeling stages.

We also account for imperfections of the hardware. Some sites are empty at the start of each shot because atoms fail to load (see Fig.~\ref{fig:diagnostics}\textbf{a} in Appendix~\ref{app:experiments} for the distribution of missing atoms). We keep only shots with at most five missing atoms ($<3\%$ of the sites), about $70\%$ of all shots (Fig.~\ref{fig:diagnostics}\textbf{b}), and exclude the missing sites when computing the observables. We further mitigate readout errors with zero-noise extrapolation (ZNE)~\cite{balewski2025} (Appendix~\ref{sec:zne}), using error rates calibrated in each session (Appendix~\ref{app:calibration}). We benchmark this mitigation against MPS simulations of a smaller lattice (Appendix~\ref{app:mps}), using the most noise-sensitive observable, the domain wall density (Fig.~\ref{fig:mps_compare}). The mitigated results agree with the simulations for most of the evolution, up to times approaching the coherence time, where deviations may be expected due to decoherence. These results validate our approach to readout error mitigation.

\section{Results}
\subsection{Non-equilibrium dynamics}
We begin by characterizing the many-body non-equilibrium dynamics of the Rydberg system as it is quenched across the weak first-order transition into the $\mathbb{Z}_3$ ordered phase. The dynamics of the excitation density $n$ are shown in Fig.~\ref{fig:time_evolution}\textbf{a} for final detunings $\Delta_f / \Omega$ ranging from 2 to 5. We observe that $n$ quickly plateaus for each final detuning value, while approaching the $1/3$ mark characteristic of the $\mathbb{Z}_3$ state for increasing final detuning value. The excitation density remains nearly constant until late times ($t > \SI{4}{\micro \second}$), where a secondary increase is observed, presumably due to the onset of atom loss as the system evolves beyond its
characteristic coherence time. This atom loss is likely driven by thermal noise \cite{bernien2017, aquila} and is misidentified during detection as a Rydberg excitation.

In contrast, the absolute value of the order parameter $|m|$ (Fig.~\ref{fig:time_evolution}\textbf{b}) shows a continuous increase throughout the evolution until decoherence. This suggests a notable separation of timescales. While the global excitation density equilibrates rapidly, these excitations continue to rearrange locally to increase the $\mathbb{Z}_3$ spatial order. This ordering process is visualized in the complex plane in Fig.~\ref{fig:time_evolution}\textbf{c,d}. Here, the complex order parameter $m$ is plotted for $\Delta_f / \Omega = 2$ (\textbf{c}) and $5$ (\textbf{d}), with the color representing the evolution time $t$. As the evolution time increases, the distribution of shots moves radially outward toward the three $1/3$ $\mathbb{Z}_3$ order positions (vertices at angles $0, 2\pi/3, 4\pi/3$). Larger final detunings bring the system closer to these values, as expected since a larger detuning, which acts as a longitudinal field, stabilizes the ordered phase.

The defect dynamics are compared against expectations from the KZM. In Fig.~\ref{fig:time_evolution}\textbf{e}, we show the vortex defect density $\rho_{0d}$. We identify three distinct regimes: (i) an ultra-fast quench regime where $\rho_{0d}$ deviates from KZM expectations and increases with time, (ii) an intermediate regime characterized by a power-law decay, which we analyze in Sec.~\ref{sec:scaling_collapse}, and (iii) a late-time regime where the density increases again. The behavior (i) is explained by noting that at the shortest times the lattice contains few domains, and since a vortex joins three distinct domains, the vortex density is low. It then increases as more domains form. We attribute the rise in vortex density in regime (iii) to decoherence as the evolution time exceeds the quantum simulator's coherence time ($t \gtrsim \SI{4}{\micro\second}$).

Similar regimes are observed for the domain wall density $\rho_{1d}$ in Fig.~\ref{fig:time_evolution}\textbf{f}. However, we note that $\rho_{1d}$ exhibits a significantly higher sensitivity to readout noise than the other observables. This is to be expected, as a single state flip anywhere in an ordered domain produces up to six such domain walls.
Consequently, the application of readout error mitigation is critical to recover the underlying physical scaling, though the high sensitivity of this observable to the correction renders the mitigated result less robust.

\subsection{Kibble--Zurek-like scaling collapse}\label{sec:scaling_collapse}
\begin{figure}[!htb]
    \centering
    \includegraphics[width=1\linewidth]{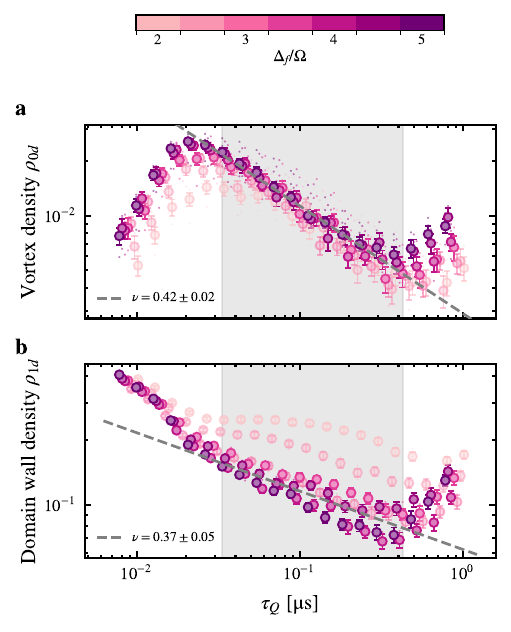}
    \caption{\textbf{Scaling collapse of the defect densities across final detunings.} \textbf{a} We observe a good collapse for $\rho_{0d}$ in the intermediate KZM range for $\Delta_f/\Omega$ values $\geq 3.5$ when we normalize the results against the quench time $\tau_Q = \Omega t/(\Delta_f - \Delta_i)$. Large markers denote results obtained by excluding three boundary layers, with consistent scaling behavior across other boundary truncations (small markers), as detailed in Fig.~\ref{fig:nu_vs_layers}. \textbf{b} Same analysis for $\rho_{1d}$, which shows reduced quality for the collapse in the same range. Faded markers show the detunings excluded from the fit, gray regions the KZM fit window, and dashed lines the power-law fits, pooled over final detunings. Appendix~\ref{app:fit} describes the fits and the uncertainties on the fitted exponents. In both panels, error bars on the large markers show the ZNE uncertainties (Appendix~\ref{sec:zne}).}
    \label{fig:kzm}
\end{figure}

\begin{figure}[!ht]
    \centering
    \includegraphics[width=1\linewidth]{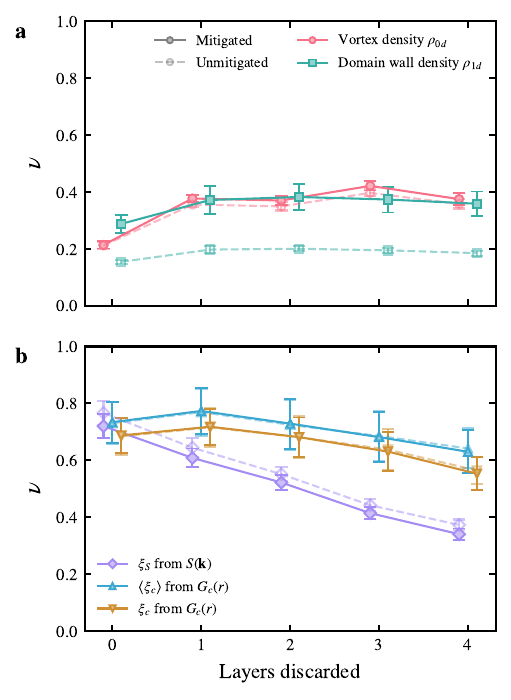}
    \caption{\textbf{Effective exponents versus readout noise and finite-size effects.} Effective exponent $\nu$ extracted from the scaling collapse of each observable as a function of the number of discarded boundary layers, for mitigated (solid lines) and unmitigated (dashed lines) results. \textbf{a} Defect densities. The vortex $\rho_{0d}$ exponent is uniform across the bulk layers and robust to readout error mitigation, whereas the domain wall $\rho_{1d}$ exponent shifts significantly under mitigation. After mitigation, the two defect exponents agree for all bulk truncations. \textbf{b} Correlation lengths $\xi_S$, extracted from the static structure factor $S(\mathbf{k})$, and $\langle\xi_c\rangle$ and $\xi_c$, extracted from the dual-lattice order-parameter correlator $G_c(r)$. The structure-factor exponent decreases steadily as boundary layers are discarded, whereas the $\langle\xi_c\rangle$ exponent is nearly independent of both the number of discarded layers and the error mitigation, and agrees with the structure-factor value for the full system. The bare $\xi_c$ gives slightly smaller exponents. Error bars are jackknife standard errors (Appendix~\ref{app:fit}).}
    \label{fig:nu_vs_layers}
\end{figure}

The scaling of the defect production with the quench time is summarized in Fig.~\ref{fig:kzm}, showing the mitigated results. In Fig.~\ref{fig:kzm}\textbf{a}, we plot the vortex defect density $\rho_{0d}$ as a function of the quench time $\tau_Q$ for final detunings $\Delta_f/\Omega$ ranging from 2 to 5. While we highlight the results for discarding 3 boundary layers, showing the other layers in small dots, we note that the results between the different bulk layers are approximately uniform for $\rho_{0d}$, as we show in Fig.~\ref{fig:nu_vs_layers}. Within the intermediate KZM window, the data for $\Delta_f/\Omega \in [3.5, 5]$ exhibit a good collapse which follows a power law. This collapse is consistent with the freeze-out hypothesis, in which the defect density is set near the transition and is independent of the quench depth in the ordered phase, and a power-law fit within this window yields an effective critical exponent $\nu$. A similar analysis is performed for the domain wall density $\rho_{1d}$ in Fig.~\ref{fig:kzm}\textbf{b}, where the collapse is qualitatively less clean than for the vortices, likely related to the sensitivity of this observable to readout error mitigation, as discussed previously.

\begin{figure*}[!tb]
    \centering
    \includegraphics[width=1\linewidth]{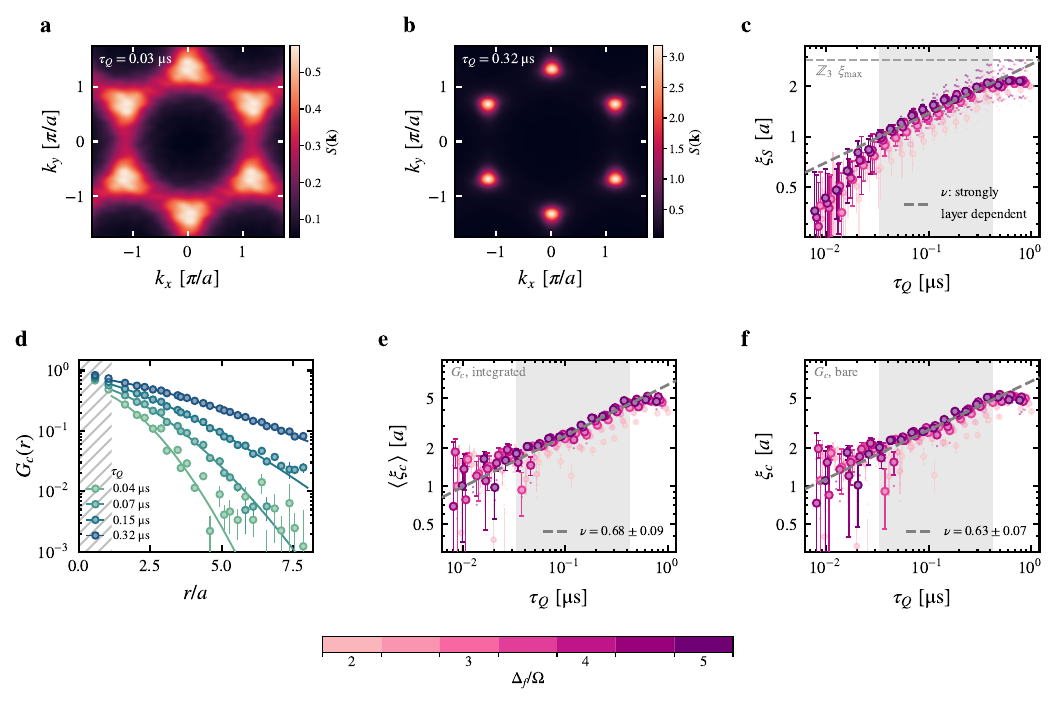}
    \caption{\textbf{Correlation lengths from the structure factor and from the dual-lattice correlator.} \textbf{a, b} Static structure factor $S(\mathbf{k})$ for $\Delta_f/\Omega=4$ at $\tau_Q=\SI{0.03}{\micro\second}$ (\textbf{a}) and $\SI{0.32}{\micro\second}$ (\textbf{b}), after discarding one boundary layer (unmitigated). The six $\mathbb{Z}_3$ peaks sharpen as the quench slows down. \textbf{c} Correlation length $\xi_S$ obtained from the inverse half-width of the $S(\mathbf{k})$ peaks. It collapses in the KZM window but saturates below the value $\xi_\text{max}$ of a perfectly ordered $\mathbb{Z}_3$ state (dashed horizontal line), at a level that depends on the number of discarded layers (small markers). \textbf{d} Connected order-parameter correlator $G_c(r)$ on the dual lattice for $\Delta_f/\Omega=4$ at four quench times, with generalized exponential fits (lines). Contact pairs (open markers, hatched region) are excluded from the fits. \textbf{e, f} Integrated correlation length $\langle\xi_c\rangle$ (\textbf{e}) and bare decay length $\xi_c$ (\textbf{f}) from these fits. Both collapse in the KZM window, with the other bulk truncations (small markers) close to the results for three discarded layers. The color bar gives $\Delta_f/\Omega$ for panels \textbf{c}, \textbf{e}, and \textbf{f}. In these panels, large markers show the results for three discarded layers, faded markers the detunings excluded from the fit, gray regions the KZM fit window, and dashed lines the pooled power-law fits. Error bars in \textbf{c} are the ZNE uncertainties (Appendix~\ref{sec:zne}). In \textbf{d} they are the standard error of the mean over the plaquette pairs in each bin, and in \textbf{e, f} the uncertainties from the fit covariance. Panels \textbf{c}--\textbf{f} show readout-error-mitigated results.}
    \label{fig:correlations}
\end{figure*}

\subsection{Correlation lengths}
We extract the correlation length in two complementary ways (Fig.~\ref{fig:correlations}). The first uses the inverse half-width at half-maximum of the peaks of the static structure factor $S(\mathbf{k})$ defined in Eq.~(\ref{eq:sf}) (Appendix~\ref{app:sf}). As the quench slows down, the six $\mathbb{Z}_3$ peaks of $S(\mathbf{k})$ sharpen (Fig.~\ref{fig:correlations}\textbf{a,b}), and the corresponding correlation length $\xi_S$ grows (Fig.~\ref{fig:correlations}\textbf{c}). Although $\xi_S$ also exhibits a good collapse in the intermediate window, the precision of the power-law fit is limited by finite-size saturation. As $\xi_S$ approaches the effective system size $\xi_\text{max}$, it necessarily plateaus, which complicates the extraction of the exponent. The saturation level depends on the number of discarded boundary layers (small markers in Fig.~\ref{fig:correlations}\textbf{c}), and so does the exponent extracted from it, as we show below. This likely reflects the finite momentum resolution of small clusters, which limits how narrow the structure-factor peak can become. For a fixed boundary cut, this sets an upper bound on the extracted $\xi_S$, which only larger arrays can lift.

This motivates a complementary definition of the correlation length directly in real space, on the dual lattice, which does not rely on resolving a peak width. We treat the local order parameter of each triangular plaquette $p$, $m_p=\sum_{k\in p}e^{2\pi i (s_k-1)/3}\,\hat{n}_k$ with $s_k\in\{1,2,3\}$ the sublattice index of site $k$, as a $\mathbb{Z}_3$ pseudo-spin on the dual honeycomb lattice (Fig.~\ref{fig:intro}\textbf{d}), and compute its connected correlator
\begin{equation}\label{eq:gc}
G_c(r)=\mathrm{Re}\left[\langle m_p m_q^*\rangle-\langle m_p\rangle\langle m_q^*\rangle\right],
\end{equation}
averaged over all plaquette pairs at dual separation $r$, binned in intervals of $\Delta r = 0.25a$. The shots populate the three ordered domains equally within statistical uncertainty, so that $\langle m_p\rangle\approx0$. The connected order-parameter correlator therefore satisfies $G_c(r)=1$ for a perfectly ordered $1/3$ state and $G_c(r)=0$ in the disordered phase, for sufficiently large $r$. Plaquettes that share one or two sites are correlated even when the underlying sites are not, which adds a short-range contribution unrelated to the ordering; we therefore exclude these contact pairs ($r\leq 2a/\sqrt{3}$; open markers in Fig.~\ref{fig:correlations}\textbf{d}). The remaining correlator is well described by a generalized exponential $G_c(r)=A\exp[-(r/\xi_c)^{\beta}]$ (lines in Fig.~\ref{fig:correlations}\textbf{d}) in terms of the distance $r = |\vec{x}_p - \vec{x}_q|$ between the centroids of plaquettes $p$ and $q$, from which we take both the bare decay length $\xi_c$ and the integrated correlation length $\langle\xi_c\rangle=(\xi_c/\beta)\,\Gamma(1/\beta)$, which reduces to the usual exponential decay length $\xi_c$ for $\beta=1$ (see Appendix~\ref{sec:gc} for details).

Both $\langle\xi_c\rangle$ and $\xi_c$ collapse across the final detunings within the KZM window (Fig.~\ref{fig:correlations}\textbf{e,f}). Unlike $\xi_S$, they barely depend on the number of discarded layers, with the results for the other bulk truncations (small markers) lying close to those for three discarded layers. Since $G_c(r)$ is independent of $r$ for a perfectly ordered state, this estimate also has no finite-size bound analogous to $\xi_\text{max}$, although $\langle\xi_c\rangle$ and $\xi_c$ become comparable to the width of the analyzed region at the slow end of the KZM window.

\subsection{Exponents of defects and correlation lengths}
To evaluate the reliability of these disparate observables, we analyze their sensitivity to boundary effects and error mitigation, as shown in Fig.~\ref{fig:nu_vs_layers}. We extract the effective exponent $\nu$ by fitting the data collapse of each observable to Eq.~(\ref{eq:kzm}), separately for every number of discarded layers (see Appendix~\ref{app:fit} for fit details). The defect exponents are shown in Fig.~\ref{fig:nu_vs_layers}\textbf{a}. The vortex exponent is remarkably uniform once the outermost layer is discarded, and it is barely affected by the readout error mitigation, with the mitigated and unmitigated results nearly overlapping. The domain wall exponent is similarly stable across the bulk layers, but it shifts substantially under mitigation, reflecting the high sensitivity of $\rho_{1d}$ to readout errors discussed above. After mitigation, the two defect exponents agree with each other for all bulk truncations, while both are suppressed for the full system, where boundary excitations contribute strongly. The agreement between defect exponents after mitigation is consistent with the smaller-array benchmark in Appendix~\ref{app:mps}. The criteria of (i) collapse and power-law fit quality, (ii) consistency across bulk truncations, and (iii) low sensitivity to readout corrections lead us to place the highest confidence in the vortex results.

We now turn to the correlation lengths in Fig.~\ref{fig:nu_vs_layers}\textbf{b}. The exponent obtained from $\xi_S$ behaves differently from the defects. Instead of settling as boundary layers are discarded, it decreases steadily as the analyzed region shrinks, consistent with the resolution limit discussed above. It falls from $\nu\approx 0.7$ for the full system to below the defect exponents for four discarded layers, and it coincides with the vortex exponent for three discarded layers. This crossing shows no indication of convergence toward a common scaling exponent. The exponent obtained from $\langle\xi_c\rangle$, on the other hand, is nearly independent of the number of discarded layers, insensitive to error mitigation, and robust to the spatial extent of the fit (Appendix~\ref{sec:gc}). The bare $\xi_c$ gives slightly smaller exponents that are equally insensitive to error mitigation but decrease somewhat more as boundary layers are discarded. Both lie at $\nu\approx 0.6$--$0.7$, clearly above the defect exponents for all bulk truncations, and both coincide with the structure-factor estimate for the full system, where the momentum resolution is highest.

\section{Discussion}
The central result of this work emerges from comparing the two panels of Fig.~\ref{fig:nu_vs_layers}, which reveals a clear discrepancy between the defects and the correlations. The effective exponents extracted from both defect densities, $\nu\approx 0.4$, fall within the range reported for the classical 3D three-state Potts model~\cite{herrmann1979, alves1991}. In contrast, the dual-lattice correlation lengths $\langle\xi_c\rangle$ and $\xi_c$ yield substantially larger exponents, $\nu\approx 0.6$--$0.7$, exceeding even the small-system estimates for the classical model. The structure-factor estimate is limited by the momentum resolution of the finite array and matches $\langle\xi_c\rangle$ and $\xi_c$ for the full system, where that resolution is highest. The simultaneous measurement of defects and correlations thus provides a direct test of the single-exponent prediction of the KZM, independent of any assumed value of $\nu$. In the standard KZM picture, the freeze-out correlation length sets the size of the ordered domains and hence the density of the defects between them. Our observation of distinct scaling exponents suggests that additional physical mechanisms contribute to the observed dynamics.

One possible origin is the weak first-order character of the transition. At a first-order transition, Kibble--Zurek scaling of topological defects has been argued to be at best approximate, even when other observables scale~\cite{zhong2025}, so defects and correlations need not follow the same exponent. In addition, nucleation of ordered-phase bubbles in the metastable disordered phase can contribute to defect formation alongside the KZM, with a relative contribution that grows as the quench slows~\cite{suzuki2024a}. For slow enough driving, nucleation controls the dynamics and the scaling acquires logarithmic corrections, as found for classical 3D Potts models~\cite{pelissetto2026}. Since this crossover is gradual, the nucleation contribution could already affect the defect scaling within our window, well before its clearest signature, a plateau or rapid decrease of the defect density, appears at the slowest quenches. Those quenches lie beyond the coherence time, where atom loss instead increases the defect density, so we cannot isolate this contribution directly. Finite-size effects may also contribute, as the dual-lattice correlation lengths become comparable to the width of the analyzed region at the slow end of the KZM window (Fig.~\ref{fig:correlations}\textbf{e,f}). Disentangling these possibilities would require larger systems and longer coherence times, giving access to slower quenches.

\section{Conclusion}
We investigated the non-equilibrium dynamics of a 180-atom triangular Rydberg lattice quenched across a weak first-order transition. The vortex and domain wall densities collapse independently of the quench endpoint and yield consistent exponents, while the correlation length extracted from the dual-lattice order parameter grows with a distinctly larger exponent. Over the accessible quench times, a single Kibble--Zurek freeze-out length therefore does not describe both the defects and the correlations.

Site-resolved snapshots from quantum simulators give access to several observables of the same non-equilibrium state, which makes such consistency tests of scaling theories possible in regimes that are hard to capture classically. Larger arrays and longer coherence times would reach the slow-quench regime, where signatures of the weak first-order character have been observed in other models~\cite{suzuki2024a, suzuki2024b, pelissetto2026}, and would help separate intrinsic effects from finite-size ones. Additionally, this work is relevant to triangular magnetic materials, such as TmMgGaO$_4$, which was recently studied using a similar Rydberg platform~\cite{leclerc2026}. Since TmMgGaO$_4$ exhibits the same disordered-to-$1/3$ transition, it would be interesting to compare our results with measurements on the material itself, which would provide a comparison in the thermodynamic limit. Such experimental benchmarking~\cite{leclerc2026, lee2026} will ultimately be necessary to validate classically intractable quantum simulations.

\begin{figure*}[!t]
    \centering
    \includegraphics[width=\linewidth]{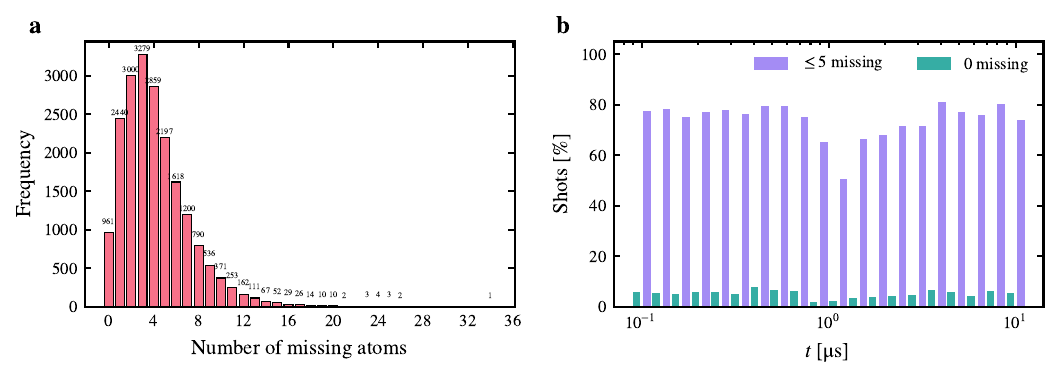}
    \caption{\textbf{Missing-atom diagnostics.}}
    \label{fig:diagnostics}
\end{figure*}

\begin{acknowledgments}
The authors thank Amazon Braket for providing the credits used for the quantum experiments through the AWS Cloud Credit for Research program. The authors thank Fumika Suzuki for helpful discussions. A.A. thanks Péter Kómár from Amazon Braket for support and discussions. P.C.L. thanks G\'abor Hal\'asz and Eugene Dumitrescu for helpful discussions. This material is based upon work supported by the Industry-University Cooperative Research Center Program at the US National Science Foundation under Grant No. 2224960. This research was supported in part by A.A.'s appointment to the Oak Ridge National Laboratory GRO Program, sponsored by the US Department of Energy (DOE) and administered by the Oak Ridge Institute for Science and Education. A.A., C.-C.J.W., A.B., and P.C.L. were supported by the Quantum Science Center (QSC), a National Quantum Information Science Research Center of the DOE led by Oak Ridge National Laboratory, for project conception, theory development, classical and quantum simulations, analysis, and writing. A.J. was supported by the DOE Office of Science, Advanced Scientific Computing Research program, Early Career Award under contract number ERKJ420.
The authors used Claude Opus (Anthropic) to help write code, analyze data, and review and revise portions of the manuscript. They critically reviewed, revised, and verified all outputs and take full responsibility for the content of this work.
\end{acknowledgments}

\section*{Author Contributions}
A.A., A.B., and P.C.L. conceptualized the project. A.B. and P.C.L. supported and supervised the project. A.A. performed the quantum experiments and data analysis. C.-C.J.W., M.L., and A.J. provided theoretical guidance. A.A. wrote the first draft of the manuscript. All authors discussed the results and contributed to the final version of the manuscript.

\section*{Competing Interests}
The authors declare no competing interests.

\appendix

\section{Quantum Analog Experiments}\label{app:experiments}
We perform the quantum experiments using QuEra's analog device Aquila~\cite{aquila}. We run experiments for the lattice shown in Fig.~\ref{fig:intro}\textbf{c} with 180 atoms in the tall geometry configuration ($\SI{75}{\micro \meter} \cross \SI{128}{\micro \meter}$). Notoriously, for tightly packed big lattices, and with experimental features utilized from Amazon Braket~\cite{braket}, the system suffers from many missing atoms in the initial configuration. A typical distribution of the number of missing atoms is shown in Fig.~\ref{fig:diagnostics}\textbf{a} for a full experiment of 20 time points with 1000 shots each. Thus, to maintain a statistical ensemble while minimizing the effect of missing atoms, we keep results with up to 5 missing atoms ($< 3\%$ of the sites). This leaves us with $\sim 70\%$ of the shots as shown in Fig.~\ref{fig:diagnostics}\textbf{b}. These missing atoms appear in the final shot bitstring as Rydberg excitations. However, we develop a missing-atom-aware analysis where we systematically ignore the empty sites entirely from the observable computations.

In our quench experiments, we evolve the system according to the waveforms shown in Fig.~\ref{fig:intro}\textbf{b}. The Rabi frequency $\Omega$ is always rapidly ramped to its maximum value in $\SI{50}{\nano \second}$, and then the detuning is ramped linearly from its most negative value to a specific final $\Delta/\Omega$ ratio, before ramping $\Omega$ down again. With such a large initial detuning magnitude, the initial ground product state configuration gives a good approximation for the true many-body system ground state, providing a suitable (negligible defect) initialization for the KZM experiments. We collect 1000 shots for every time point, and discard shots with more than five missing atoms, as explained previously. We perform experiments for a logarithmically uniform time grid ranging from $\SI{0.1}{\us}$ to $\SI{10}{\us}$. The third-to-last time point is missing for $\Delta_f/\Omega = 2$. This point lies outside the KZM fit window and was not re-collected.

\section{Static structure factor and correlation length}\label{app:sf}
\begin{figure}[!t]
    \centering
    \includegraphics[width=1\linewidth]{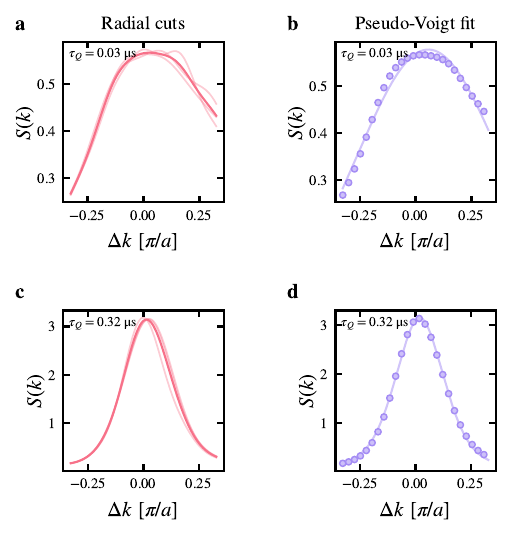}
    \caption{\textbf{Static structure factor and correlation length extraction.}}
    \label{fig:sf_correlation}
\end{figure}

We start by computing the connected density--density correlator $C_{ij} = \langle \hat{n}_{i} \hat{n}_{j}\rangle - \langle \hat{n}_{i}\rangle\langle \hat{n}_{j}\rangle$ over all retained shots, and obtain the static structure factor $S(\mathbf{k})$ of Eq.~(\ref{eq:sf}) from its Fourier transform, with $\mathbf{k}$ a dimensionless reduced wavevector in units of $\pi/a$ (so that $|\mathbf{k}|=1$ corresponds to physical momentum $\pi/a$) and $\mathbf{r}_{i}$ the physical atomic positions. All $N^{2}$ ordered pair displacements $\mathbf{r}_{i}-\mathbf{r}_{j}$, including $i=j$, are binned into their unique values (exploiting the translational redundancy of the triangular lattice), and $S(\mathbf{k})$ is evaluated on a uniform grid $\mathbf{k}\in[-k_{\max},k_{\max}]^{2}$ with $k_{\max}=1.75$ and grid spacing $\delta k = 10^{-2}$, in units of $\pi/a$. To identify the ordering wavevector, we mask a disk of radius $0.2 k_{\max}$ around the $\boldsymbol{\Gamma}$ point ($\mathbf{k}=0$) to suppress the residual zero-momentum peak and take the maximum of the remaining spectrum, which gives a peak wavevector $\mathbf{k}_{\star}$ at radius $k_{\star}=|\mathbf{k}_{\star}|$. The $\mathbb{Z}_3$ order produces six peaks on the circle $|\mathbf{k}|=k_{\star}$, which are equivalent by symmetry for the infinite triangular lattice but only approximately so for our finite, elongated array; we therefore average over them. We extract a one-dimensional radial cut through each peak by bilinear interpolation of $S(\mathbf{k})$ along rays from $\boldsymbol{\Gamma}$ at angles $\{\theta_{0}+2\pi n/6\}_{n=0}^{5}$ (with $\theta_{0} = \arg\mathbf{k}_{\star}$), each sampled at $100$ equispaced points over the radial window $[\tfrac{3}{4}k_{\star}, \tfrac{5}{4}k_{\star}]$, and average the six cuts point by point, which reduces the statistical noise of the peak profile. The averaged profile is then fitted by nonlinear least squares to the pseudo-Voigt function
\begin{equation}
\begin{split}
    f(k) = A\Big[&\eta\,\frac{1}{1+\big((k-k_{0})/\gamma\big)^{2}} \\
    &+ (1-\eta)\exp\!\Big(\!-\ln 2\cdot\frac{(k-k_{0})^{2}}{\gamma^{2}}\Big)\Big],
\end{split}
\label{eq:pseudovoigt}
\end{equation}
with $k_0$ the fitted peak position, close to $k_\star$, and parameterized so that the Lorentzian and Gaussian components share a common half-width at half-maximum $\gamma$, with $\eta\in[0,1]$ linearly interpolating between the two functions. Because $\gamma$ is expressed in the same dimensionless units of $\pi/a$ as $\mathbf{k}$, its physical counterpart is $\gamma_{q} = (\pi/a)\gamma$; identifying this with the inverse correlation length of the Ornstein--Zernike form $S(q)\propto 1/\big((q-q_{0})^{2}+\xi_S^{-2}\big)$, with $q=(\pi/a)k$ and $q_0=(\pi/a)k_0$, gives the correlation length in units of the lattice spacing,
\begin{equation}
    \xi_S/a \equiv \frac{1}{\pi\gamma},
\end{equation}
with its uncertainty propagated linearly from the least-squares covariance of $\gamma$. For the mitigated results, the whole procedure, from the structure factor to the fit, is repeated for every resampled realization of the ZNE procedure of Appendix~\ref{sec:zne}, and ZNE is applied to $\xi_S$ itself. The error bars of the mitigated $\xi_S$ are therefore the ZNE uncertainties. The same procedure is applied, in parallel, to the full lattice and to the bulk-truncated lattices (one to four peeled boundary layers). Short and long time examples are shown in Fig.~\ref{fig:sf_correlation} for $\Delta_f/\Omega=4$ after discarding one boundary layer. Panels \textbf{a} and \textbf{c} show the six radial cuts (light lines) and their average (dark line), and panels \textbf{b} and \textbf{d} the pseudo-Voigt fit (line) to the averaged profile (points). The corresponding structure factors are shown in Fig.~\ref{fig:correlations}\textbf{a,b}.

\begin{figure}[!t]
    \centering
    \includegraphics[width=1\linewidth]{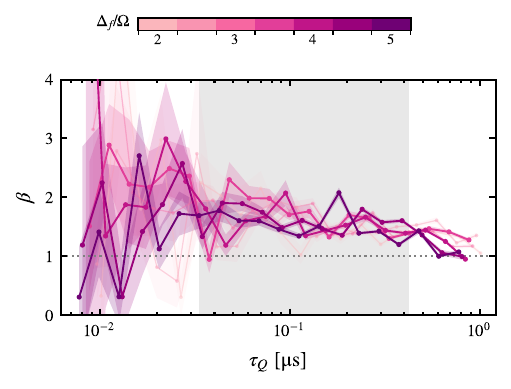}
    \caption{\textbf{Shape of the dual-lattice correlator.}}
    \label{fig:gc_fits}
\end{figure}

\section{\texorpdfstring{Dual-lattice order-parameter correlation length}{Dual-lattice order-parameter correlation length}}\label{sec:gc}
To complement the structure-factor analysis, we extract a correlation length directly on the dual lattice from the connected correlator $G_c(r)$ of the plaquette order parameter $m_p$, Eq.~(\ref{eq:gc}). For every plaquette pair $(p,q)$, we evaluate the correlator over the retained shots, ignoring in each shot the plaquettes that contain a missing atom, and assign the pair the distance $r$ between the plaquette centroids on the dual lattice. The pairs are grouped into bins of width $0.25a$ in $r$, keeping bins with at least ten pairs, and $G_c(r)$ is the mean over the pairs in each bin, with the standard error over these pairs as its uncertainty. The readout error mitigation follows the ZNE procedure of Appendix~\ref{sec:zne}, applied directly to the correlator of each pair before any fit, with linear extrapolation in both noise amplification factors. Example correlators are shown in Fig.~\ref{fig:correlations}\textbf{d} for $\Delta_f/\Omega=4$ at four quench times. All results in this appendix are mitigated, and those in Figs.~\ref{fig:correlations}\textbf{d--f} and~\ref{fig:gc_fits} are shown after discarding three boundary layers, with gray regions marking the KZM fit window and faded markers the detunings excluded from the fit.

\begin{figure*}[!t]
    \centering
    \includegraphics[width=1\linewidth]{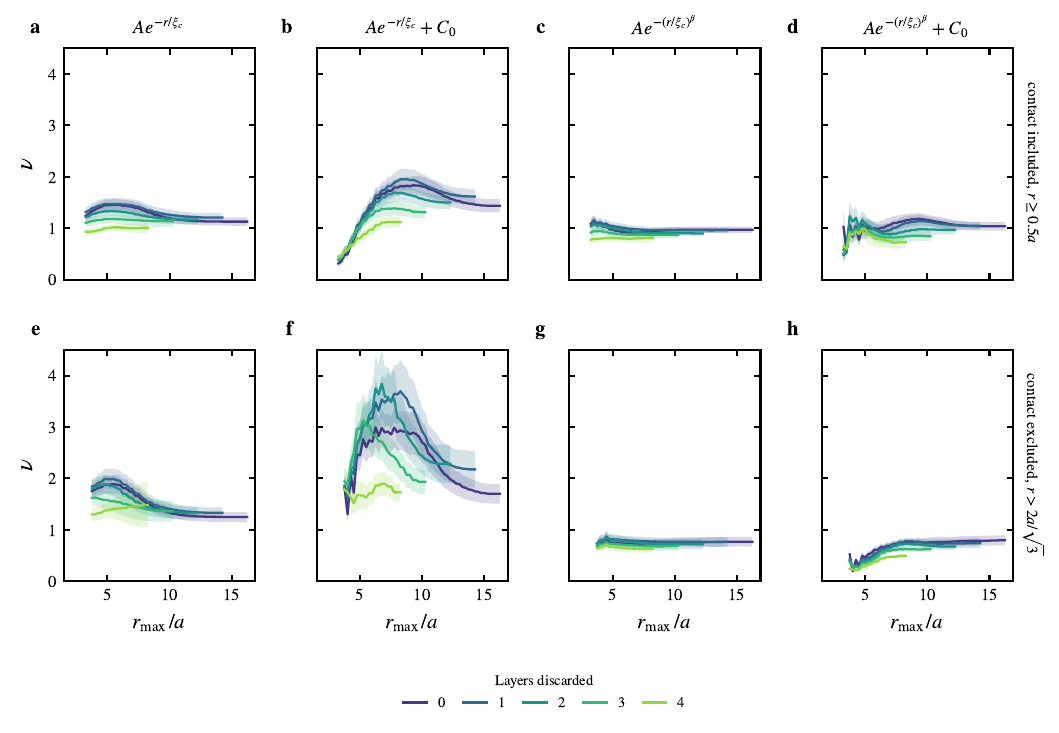}
    \caption{\textbf{Robustness of the dual-lattice exponent to the fit model and range.}}
    \label{fig:gc_rmax}
\end{figure*}

Plaquettes that share sites are correlated even when the underlying sites are not. A shared site enters $m_p$ and $m_q$ with the same phase, so for uncorrelated sites $G_c$ reduces to $\sum_{k\in p\cap q}\langle \hat{n}_k\rangle(1-\langle \hat{n}_k\rangle)\geq0$, the summed occupation variance of the shared sites. These contact pairs therefore behave differently from the majority of pairs, which share no sites, and cannot be described by the same function of $r$. On the dual lattice, edge-sharing plaquettes (two shared sites) lie at $r=a/\sqrt{3}$ and vertex-sharing plaquettes (one shared site) at $r=a$ and $r=2a/\sqrt{3}$, while all pairs at larger separations share no sites. We therefore restrict the fits to $r>2a/\sqrt{3}$, the first retained separation being $\sqrt{7/3}\,a\approx1.53a$.

\begin{figure*}[!t]
    \centering
    \includegraphics[width=1\linewidth]{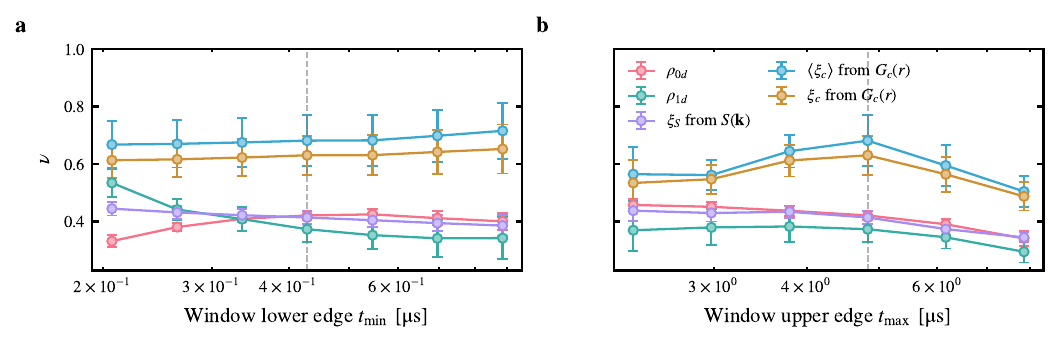}
    \caption{\textbf{Extracted exponent versus fit window shifts.}}
    \label{fig:fit}
\end{figure*}

Over $2a/\sqrt{3}<r\leq8a$, we fit the binned correlator, weighted by its uncertainty, to the generalized exponential $G_c(r)=A\exp[-(r/\xi_c)^{\beta}]$, using several starting points and keeping the best fit. The fits describe the data well across the quench window (Fig.~\ref{fig:correlations}\textbf{d}). Apart from a single poorly constrained early point, the shape parameter within the KZM window lies at $\beta\approx1.2$--$2.3$ and drifts slowly downward with $\tau_Q$ (Fig.~\ref{fig:gc_fits}), so the decay is compressed rather than purely exponential; at the fastest quenches the correlations are too short for $\beta$ to be constrained. In Fig.~\ref{fig:gc_fits}, lines connect the fits for each final detuning, the shaded bands give the fit uncertainty of $\beta$, and the dotted line marks a pure exponential decay, $\beta=1$. Since the shape of the decay changes with $\tau_Q$, we characterize it by the integrated correlation length $\langle\xi_c\rangle=\int_0^\infty dr\,e^{-(r/\xi_c)^{\beta}}=(\xi_c/\beta)\,\Gamma(1/\beta)$, which reduces to $\xi_c$ for $\beta=1$, with its uncertainty propagated from the fit covariance. Using the bare $\xi_c$ instead lowers the extracted exponents only slightly (Figs.~\ref{fig:correlations}\textbf{f} and~\ref{fig:nu_vs_layers}\textbf{b}) and leaves our conclusions unchanged.

The resulting $\langle\xi_c\rangle$ collapses across the final detunings $\Delta_f/\Omega\in[3.5,5]$ (Fig.~\ref{fig:correlations}\textbf{e}) and shows three regimes: unstable behavior for the fastest quenches, a power-law growth within the KZM window, and a flattening for the slowest quenches, which lie beyond the coherence time. The exponent $\nu$ is extracted with the pooled fit and jackknife uncertainty described in Appendix~\ref{app:fit}, yielding the values shown in Fig.~\ref{fig:nu_vs_layers}\textbf{b}.

To test the robustness of this procedure, Fig.~\ref{fig:gc_rmax} shows the extracted exponent as a function of the upper edge $r_{\max}$ of the fit range for four fit models. These are the exponential $Ae^{-r/\xi_c}$ and the generalized exponential $Ae^{-(r/\xi_c)^{\beta}}$, each with and without a constant offset $C_0$. Each model is fitted both with ($r\geq0.5a$) and without ($r>2a/\sqrt{3}$) the contact pairs. For the generalized exponential, $\nu$ is obtained from $\langle\xi_c\rangle$, and the scans are shown for all numbers of discarded layers, with shaded bands giving the jackknife uncertainty. Each scan extends to the farthest pair of the respective region and requires at least eight bins in the fit range. The generalized exponential without offset is the only model whose exponent is essentially independent of $r_{\max}$, both with and without the contact pairs. The exponential models drift strongly with $r_{\max}$, and adding an offset makes the exponent depend on $r_{\max}$ for both forms. This motivates our choice of the generalized exponential over a pure exponential decay.

\begin{figure*}[!t]
    \centering
    \includegraphics[width=\linewidth]{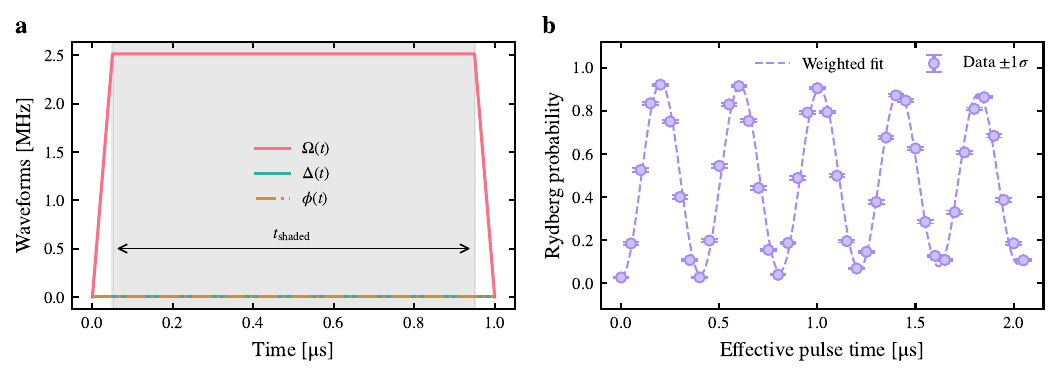}
    \caption{\textbf{Damped Rabi oscillation calibration.}}
    \label{fig:calibration}
\end{figure*}

\section{KZM Fit Window and Uncertainty Estimation}\label{app:fit}
The KZM scaling exponents reported in Fig.~\ref{fig:nu_vs_layers} are extracted by a weighted linear regression in log-log space against the model $\log y = \log A + \alpha(\nu) \log \tau_Q$, where the slope $\alpha(\nu)$ is fixed by the observable: $\alpha_{\rho_{0d}} = -2\nu/(1+\nu)$, $\alpha_{\rho_{1d}} = -\nu/(1+\nu)$, $\alpha_\xi = +\nu/(1+\nu)$. We assume a Lorentz-invariant dynamical exponent $z = 1$ throughout~\cite{sachdev2011}, and we restrict $\nu \in [0, 3]$ during the fit. The log-space standard deviation is taken as $\sigma_i/y_i$, where $\sigma_i$ is floored at $1\%$ of the median observable value to prevent near-zero points from dominating the fit.

The fit window pools data across the four detuning ratios $\Delta_f/\Omega \in \{3.5, 4, 4.5, 5\}$. Lower ratios ($\Delta_f/\Omega \in \{2, 2.5, 3\}$) are excluded due to their collapse quality, which stems from the sensitivity of the phase boundary to the critical region. The system at these detunings does not reach the $\mathbb{Z}_3$ ordered phase deeply enough for the freeze-out picture to apply. For each retained ratio, we use eleven time points spanning $t = \SI{0.428}{\micro \second}$ to $\SI{4.83}{\micro \second}$. These are entries 6--16 of our (zero-indexed) 20-point logarithmically uniform time grid spanning $\SI{0.1}{\micro \second}$ to $\SI{10}{\micro \second}$. The lower cutoff is set just above the early peak in $\rho_{0d}$ (around $t \sim \SI{0.3}{\micro \second}$ in Fig.~\ref{fig:time_evolution}\textbf{e}). The upper cutoff is set just above the device coherence time $t_\text{coherence} \approx \SI{4}{\micro \second}$. The corresponding range of quench times is $\tau_Q \in [\SI{0.033}{\micro\second}, \SI{0.42}{\micro\second}]$ across the four ratios, slightly over one decade.

Uncertainties on $\nu$ are estimated by a jackknife analysis. Given the $N = 44$ pooled $(\tau_Q, y)$ points (four ratios $\times$ eleven time points), we form $N$ leave-one-out resamples, refit each, and compute the jackknife standard error
\begin{equation}
    \sigma_\nu = \sqrt{\tfrac{N-1}{N}\sum_{i=1}^N (\hat\nu_{i} - \overline{\hat\nu})^2},
\end{equation}
where $\overline{\hat\nu}$ is the mean of the leave-one-out estimates $\hat\nu_{i}$. The extracted exponents after discarding three boundary layers are shown in Fig.~\ref{fig:fit}. Extending the fit window outward on either side enters non-KZM regimes. Inward shifts of the fit window change $\nu$ by about its jackknife uncertainty or less for all observables, including both dual-lattice correlation lengths.

\section{Readout error calibration}\label{app:calibration}
The readout error mitigation of Appendix~\ref{sec:zne} requires two calibrated error rates: $\varepsilon_{01}$, the probability of measuring an atom in the ground state as excited, and $\varepsilon_{10}$, the probability of measuring an atom in the Rydberg state as unexcited. To extract them, we prepare a 40-atom square array (in the $\SI{75}{\micro \meter} \cross \SI{128}{\micro \meter}$ geometry) with a spacing of $\SI{18}{\micro \meter}$, which makes the Rydberg interactions negligible while maximizing the number of atoms. The array is driven with the waveforms shown in Fig.~\ref{fig:calibration}\textbf{a}, where $\Omega(t)$ is ramped to its maximum value within $t_\text{ramp} = \SI{50}{\nano \second}$, the smallest hardware time step. We run a null program and a series of programs in which the duration $t_\text{shaded}$ of the shaded region increases from zero in steps of $t_\text{ramp}$. Apart from the null program, the effective duration of the pulse is $t_\text{shaded} + t_\text{ramp}$, which accounts for the $\Omega(t)$ ramps.

We average the measured Rydberg probability over the 40 atoms and 100 shots, giving 4000 samples per time step. After filtering out the missing atoms, we fit the measured probability versus the effective pulse time (Fig.~\ref{fig:calibration}\textbf{b}) to the anchored damped Rabi oscillation model
\begin{equation}
    P_{\text{Rydberg}}(t) = (\varepsilon_{01} + A) - Ae^{-\kappa t} \cos(\Omega t),
\end{equation}
such that $P_{\text{Rydberg}}(0) = \varepsilon_{01}$, since for the null program only a readout error can produce a Rydberg excitation. At long times, the atoms are in an equal mixture of the ground and Rydberg states, so $P_{\text{Rydberg}}(\infty) = \varepsilon_{01} + A$ must equal $\frac{1}{2}\varepsilon_{01} + \frac{1}{2}(1-\varepsilon_{10})$, which gives $\varepsilon_{10} = 1 - 2A - \varepsilon_{01}$. We perform the calibration before and after each data-collection session. The two results of each session agree within their error bars, so we use their average for the error mitigation of that session. Typical values of $\varepsilon_{01}$ range from $0.01$ to $0.03$, and those of $\varepsilon_{10}$ from $0.05$ to $0.07$; the larger $\varepsilon_{10}$ is consistent with the finite lifetime of the Rydberg state during readout.

\section{Zero-noise Extrapolation (ZNE) Readout Error Mitigation}\label{sec:zne}
We mitigate readout errors with ZNE, closely following Ref.~\cite{balewski2025}. Readout errors on QuEra's Aquila device are characterized by two asymmetric single-qubit error rates $\varepsilon_{10}$ and $\varepsilon_{01}$, which we calibrate as described in Appendix~\ref{app:calibration}. We apply ZNE to mitigate these readout errors via a factorized two-step procedure over a 2D noise amplification grid $(\lambda_{10}, \lambda_{01})$, whose factors independently scale $\varepsilon_{10}$ and $\varepsilon_{01}$, respectively.

For each grid point $(\lambda_{10}, \lambda_{01}) \neq (1, 1)$, we artificially amplify the readout noise by applying an additional stochastic bit-flip channel on top of the device noise. To achieve a target total flip probability of $\lambda_{10} \varepsilon_{10}$ (and $\lambda_{01} \varepsilon_{01}$), we compose the existing device channel with an incremental channel. For the $1 \to 0$ channel, composing flip probability $\varepsilon_{10}$ with an additional flip of probability $\delta_{10}$ gives, to leading order in the error rates, a total probability $\varepsilon_{10} + \delta_{10}(1 - \varepsilon_{10})$. Setting this equal to $\lambda_{10} \varepsilon_{10}$ and solving yields the incremental flip probabilities
\begin{equation}
    \delta_{10} = \frac{\varepsilon_{10} (\lambda_{10} - 1)}{1 - \varepsilon_{10}}, \qquad \delta_{01} = \frac{\varepsilon_{01}(\lambda_{01} - 1)}{1 - \varepsilon_{01}}.
\end{equation}
At each grid point $(\lambda_{10}, \lambda_{01})$, we generate $N_\text{resample}$ independent realizations by first bootstrap-resampling the original measurement shots with replacement, then applying the incremental bit-flip channel to the resampled ensemble. The observable is evaluated on each realization, and the mean and standard deviation over the realizations serve as its estimate and uncertainty.

\begin{figure}[!t]
    \centering
    \includegraphics[width=\linewidth]{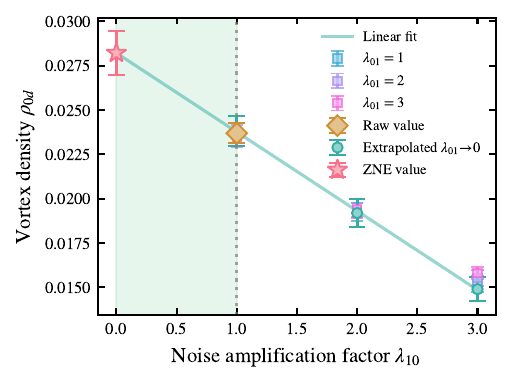}
    \caption{\textbf{Readout error mitigation using ZNE.}}
    \label{fig:zne}
\end{figure}

\begin{figure*}[!t]
    \centering
    \includegraphics[width=1\linewidth]{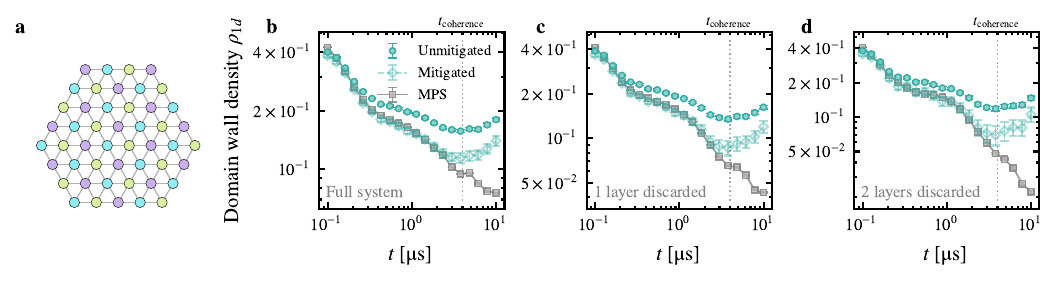}
    \caption{\textbf{MPS benchmarking lattice and domain wall results.}}
    \label{fig:mps_compare}
\end{figure*}

The mitigated expectation value is recovered via a two-step linear extrapolation. In Step 1, for each fixed $\lambda_{10}$ we perform a weighted linear regression of $\langle O \rangle(\lambda_{10}, \lambda_{01})$ in $\lambda_{01}$ and extrapolate linearly to $\lambda_{01} = 0$. This linear model is justified because $\varepsilon_{01}$ is smaller and the $\lambda_{01}$-dependence is expected to be weak. In Step 2, the intermediate values $\langle O \rangle(\lambda_{10}, 0)$ are extrapolated linearly to $\lambda_{10} = 0$ with a weighted fit,
\begin{equation}
    \langle O \rangle(\lambda_{10}, 0) \approx c_0 + c_1 \lambda_{10},
\end{equation}
and the mitigated value is the extrapolated intercept $c_0$. Its uncertainty, which we refer to as the ZNE uncertainty, is obtained from the covariance matrix of the weighted least-squares fit. All fits are weighted by the inverse uncertainty at each noise level. Figure~\ref{fig:zne} shows an example for the vortex density of the full system at $\Delta_f/\Omega = 4$ and $t \approx \SI{1.13}{\us}$, with $N_\text{resample} = 50$ and $\lambda_{10}, \lambda_{01} \in \{1, 2, 3\}$. The dotted line marks the device noise level $\lambda_{10} = 1$, and the shaded region the extrapolation to zero noise.

\section{Benchmarking device and readout error mitigation with MPS}\label{app:mps}

To benchmark our readout error mitigation, we reproduce the main-text quench protocol on a
classically tractable smaller instance: a three-shell triangular lattice of $48$ atoms (Fig.~\ref{fig:mps_compare}\textbf{a}) at the same blockade ratio $R_{b}/a = 1.2$ and driven by the same
waveform as the main-text experiments, sweeping the same twenty evolution times log-spaced between \SI{0.1}{\micro\second} and \SI{10}{\micro\second} and terminating at the detuning ratio $\Delta_{f}/\Omega = 4$. We integrate the Rydberg Hamiltonian, including the full long-range $1/r^{6}$ interaction and the \SI{50}{\nano\second} $\Omega$ slew ramps of the analog pulse schedule, with a two-site time-dependent variational principle (TDVP) algorithm acting on a matrix-product-state (MPS) ansatz of bond dimension $\chi_{\max} = 256$ and truncation cutoff $10^{-10}$, implemented using \texttt{ITensors.jl}~\cite{itensor_a, itensor_b}; observables at each time point are estimated from $10^{4}$ Monte Carlo samples drawn from the final MPS. The evolution is initialized in the product state $\ket{g}^{\otimes N}$ (the exact ground state at $t = 0$, where $\Omega = 0$ and $\Delta_{i} = \SI{-20}{\MHz}$) and the integration step is bounded by the stricter of ten steps across each slew ramp and four hundred steps across the linear detuning ramp.

We compare the noise-free MPS trajectory with the experimental data, both before and after applying the ZNE readout error mitigation, for the domain wall density $\rho_{1d}$ (Fig.~\ref{fig:mps_compare}\textbf{b--d}). To assess edge effects, we evaluate it on the full lattice and after discarding one and two boundary layers. The unmitigated data deviate from the simulation already at early times, whereas the mitigated data track the MPS curves within statistical uncertainty for most of the evolution, departing from them as the device coherence time $t_{\mathrm{coherence}} \approx \SI{4}{\micro\second}$~\cite{aquila} is approached, where coherent dynamics are no longer resolvable. The excitation and vortex densities show similar agreement, while the order-parameter magnitude falls below the ideal dynamics at late times, a deviation that readout mitigation does not affect.

\bibliography{main}

\end{document}